\documentclass[12pt]{article}

\usepackage[letterpaper,margin=1in]{geometry}
\usepackage[T1]{fontenc}
\usepackage[utf8]{inputenc}
\usepackage{lmodern}
\usepackage{microtype}
\usepackage{setspace}
\usepackage[backend=biber,style=numeric,sorting=none,maxnames=2,minnames=1,giveninits=true,natbib=true,doi=false,url=false,isbn=false]{biblatex}
\usepackage[hidelinks]{hyperref}
\DeclareFieldFormat{labelnumberwidth}{#1.}
\DeclareFieldFormat[article]{title}{#1}
\DeclareFieldFormat[article]{pages}{#1}

\DeclareNameAlias{author}{family-given}
\DefineBibliographyStrings{english}{andothers={\mkbibemph{et al.}}}
\DeclareBibliographyDriver{article}{%
  \usebibmacro{bibindex}%
  \usebibmacro{begentry}%
  \printnames{author}%
  \setunit{\space}%
  \printtext[parens]{\printfield{year}}%
  \setunit{\space}%
  \printfield{title}%
  \addperiod\space%
  \printfield[emph]{journaltitle}%
  \setunit{\space}%
  \printfield{volume}%
  \setunit{\addcomma\space}%
  \printfield{pages}%
  \usebibmacro{finentry}%
}

\title{Can predation sustain life in the deep biosphere?}
\author{Jay T. Lennon\\
\small Department of Biology, Indiana University, Bloomington, Indiana, USA\\
\small \texttt{lennonj@iu.edu}}
\date{}

\begin{document}
\maketitle

\begin{abstract}
The deep biosphere supports abundant and diverse microbial communities despite scarce energy and nutrients. Genomic evidence suggests predation may allow some bacteria to persist in these ecosystems. Encounter calculations expose the challenge of finding prey, while patchiness and metabolic flexibility may ease that constraint and shape when predation is feasible.
\end{abstract}

\section*{Main Text}

For billions of years, microorganisms have been evolving in ways that allow them to inhabit some of the most extreme environments on Earth. They not only survive but thrive in acidic hot springs, subzero brine pools, and high-pressure ocean trenches. The deep biosphere is a vast ecosystem that poses a different challenge to life. Far below the planet's surface, sediments and soils harbor diverse microbial communities despite the vanishingly small quantities of energy and nutrients supplied from above \citep{Hoehler2013}. How do these microbes make a living where resources are so scarce? In a recent study, Wan and colleagues propose that some members of the bacterial lineage \textit{Aridivitia} have adapted to the oligotrophic conditions of deep soils by preying upon neighboring microbes \citep{Wan2026}.

Microbial predation takes many forms. Some bacterial predators attach to and invade prey cells, some hunt in groups, and others kill prey at a distance by releasing diffusible compounds into the environment \citep{Vasse2026}. Despite this diversity, the mechanisms of prey capture and consumption have only been studied in detail for a small number of bacterial predators. Using comparative genomics, Wan and colleagues identified genes in \textit{Aridivitia} that are consistent with predation involving direct contact with their prey \citep{Wan2026}. First, many \textit{Aridivitia} genomes encode pili that could help cells attach to prey after an encounter. To access prey contents, an attached predator would need to disrupt the cell envelope. All the genomes encode at least one family of toxins that could form pores in prey membranes, and more than 70\% encode enzymes that could degrade bacterial cell walls. The predator would then need to digest and take up the contents of lysed cells. \textit{Aridivitia} genomes encode secreted peptidases that could break down prey proteins, along with transporters that could import the released substrates. Some predation-associated genes expressed in deep soil also occur in well-characterized predators such as the epibiotic \textit{Micavibrio} and invasive \textit{Bdellovibrio} \citep{Vasse2026}. Although several predation-associated genes are expressed in deep soil, the study does not directly show \textit{Aridivitia} capturing or consuming prey.

The genomic evidence raises a basic question about life in the deep biosphere. Could \textit{Aridivitia} encounter prey often enough for predation to be a feasible strategy? Consider a soil environment containing approximately $10^6$ bacterial cells g$^{-1}$ of dry soil \citep{Frindte2020}. At a bulk density of $1.5\,\mathrm{g\,cm^{-3}}$ \citep{Qiao2018}, there would be $1.5\times10^6$ cells cm$^{-3}$ of soil. Not all bacteria will be suitable prey, owing to differences in cell-envelope properties and other features \citep{Jurkevitch2000}. Because \textit{Aridivitia}'s prey range is unknown, we will assume that half the cells are potentially susceptible to predation. We also assume that suitable prey are independently and randomly located at a constant density of $0.75\times10^6$ cells cm$^{-3}$ of soil. Under this Poisson model, a predator traveling along a straight path has about a 31\% chance of contacting at least one susceptible cell over a one-meter path. It would need to travel about eight meters to have a 95\% chance of encountering at least one suitable prey cell. How long might that search take? Wan and colleagues infer that \textit{Aridivitia} moves via pili along surfaces \citep{Wan2026}, although its motility has not been measured. Using speeds measured in other twitching bacteria as a rough guide ($0.2$--$1.6\,\mu\mathrm{m\,s^{-1}}$) \citep{Skerker2001,Eriksson2015}, traveling eight meters continuously would take about 58 to 460 days, or roughly two to fifteen months. These calculations suggest that prey encounter could impose a substantial constraint on predation in deep soil (see Supplementary Information for more detail).

This simple model overlooks the heterogeneity of real soil. This complex matrix contains a pore network that affects how microorganisms move and how they are distributed. At the microscale, bacteria often occur in aggregates \citep{Raynaud2014}. Clustering could increase the payoff if an \textit{Aridivitia} cell reaches a dense patch of suitable prey. But isolated patches, separated by disconnected water films, could make prey even harder to reach. Thus, the key unknown is not just the average prey abundance, but whether \textit{Aridivitia} and suitable prey can access the same microsites. The model also assumes that a predator follows a straight path. If \textit{Aridivitia} can detect and respond to cues that guide it toward prey, this could increase its chance of encounter and shorten its search time.

It is important to note, however, that predation is only one part of \textit{Aridivitia}'s resource budget. It is equipped with a much broader range of metabolic strategies \citep{Wan2026}. Its genomes encode enzymes for degrading carbohydrates, proteins, and other organic compounds. About two-thirds of the metagenomically assembled genomes (MAGs) encode carbon monoxide dehydrogenase for CO oxidation, and 32 encode hydrogenases that could support H$_2$ use. Nearly all MAGs encode genes for aerobic respiration, while subsets have the potential for anaerobic respiration using fumarate, nitrite, or nitrous oxide as terminal electron acceptors. Some genomes also suggest a capacity for fermentation. In combination, these pathways could provide energy and carbon to support its metabolism, so prey need not be \textit{Aridivitia}'s sole resource. Instead, prey could supply amino acids, vitamins, and cofactors that appear to be missing from \textit{Aridivitia}'s streamlined genome \citep{Wan2026}.

Together, genomic evidence and encounter calculations open a set of testable questions about how predation contributes to life in deep soil. The next steps are to identify \textit{Aridivitia}'s prey, determine how predator and prey are distributed within the soil matrix, and measure what \textit{Aridivitia} gains from prey consumption. Genome-guided enrichment with candidate prey could support efforts to cultivate this lineage \citep{Armetta2025}. Direct imaging could reveal attachment and prey damage, while isotope labeling could trace prey-derived carbon or nutrients into \textit{Aridivitia}. Quantifying the flow of prey-derived energy and nutrients into \textit{Aridivitia} could reveal how predation shapes food-web dynamics and the functioning of the deep biosphere.

\section*{Acknowledgments}
I acknowledge support from the National Institutes of Health (R35GM161372 to JTL). Code used in calculations can be found at \url{https://github.com/LennonLab/aridivitia}.

\printbibliography[heading=bibintoc,title={References}]

\end{document}


\small
\begin{center}
{\small Supplementary information for:\par}
\vspace{3pt}
{\large\bfseries Can predation sustain life in the deep biosphere?\par}
\vspace{4pt}
Jay T. Lennon\par
{\small
Department of Biology, Indiana University, Bloomington, Indiana, USA\par
\texttt{lennonj@iu.edu}\par
}
\end{center}

\vspace{-4pt}

\textbf{Overview.} The following back-of-the-envelope model estimates the probability of a predator contacting prey along a path through deep soil, and the time required to travel that path. It provides an illustrative baseline, rather than a model of movement through the full soil pore network.

\vspace{4pt}

\textbf{Prey density.} Because bacterial abundance varies with site, depth, and assay, we use $N_g=10^6\,\mathrm{cells\,g^{-1}}$ dry soil as a hypothetical, order-of-magnitude input, not as a site-specific estimate. Kieft \textit{et al.} (1993) reported direct microscopic counts ranging from \(3.2\times10^4\) to \(1.3\times10^7\) cells g\(^{-1}\) in deep subsurface samples collected at sites in Nevada, Idaho, and Washington (USA) \citep{Kieft1993}. In a Brazilian Ferralsol, Pereira \textit{et al.} (2017) measured \(2.4\times10^6\) to \(2.3\times10^7\) 16S rRNA gene copies g\(^{-1}\) at 7–8 m \citep{Pereira2017}. In an Iranian loess–paleosol sequence, Frindte \textit{et al.} (2020) found that 16S rRNA gene copy numbers below 7.5 m did not exceed \(1.9\times10^7\) copies g\(^{-1}\), with values below \(10^6\) copies g\(^{-1}\) mainly in loess horizons \citep{Frindte2020}. In Iowa agricultural soils (USA), Hao \textit{et al.} (2021) reported an average of \(1.25\times10^7\) 16S rRNA gene copies g\(^{-1}\) among quantifiable samples at 150–180 cm. However, many samples from 120–180 cm were below the assay’s detection limit of \(10^6\) copies g\(^{-1}\) \citep{Hao2021}. Together, these observations support using \(10^6\) cells g\(^{-1}\) as a reasonable input for our calculations. 

\vspace{4pt}

\textbf{Conversion to volumetric density.} To convert cell abundance per gram of dry soil to abundance per cubic centimeter of bulk soil, we use a dry bulk density of $b=1.5\,\mathrm{g\,cm^{-3}}$ for the Loess Plateau. Qiao \textit{et al.} (2018) measured bulk densities of \(1.40\)--\(1.92\,\mathrm{g\,cm^{-3}}\) along a profile extending to 204 m \citep{Qiao2018}. Zhu \textit{et al.} (2019) estimated a regional mean of \(1.58\,\mathrm{g\,cm^{-3}}\) for loess between the surface and bedrock \citep{Zhu2019}. With these values we estimate volumetric density $N_v$ as follows:

\vspace{4pt}

\begin{equation}
N_v = N_g \times b
=(10^6\,\mathrm{cells\,g^{-1}})
(1.5\,\mathrm{g\,cm^{-3}})
=1.5\times10^6\,\mathrm{cells\,cm^{-3}}.
\end{equation}

\vspace{4pt}

\textbf{Susceptible prey.} Not all bacteria are suitable prey. Susceptibility can vary with cell-envelope properties and other traits \citep{Jurkevitch2000}. Since the prey range of Aridivitia is unknown, we assume that half of the bacterial cells are potentially susceptible to predation, setting $s=0.5$. The suitable-prey density then becomes:

\vspace{4pt}

\begin{equation}
N_s=N_v s
=(1.5\times10^6\,\mathrm{cells\,cm^{-3}})(0.5)
=7.5\times10^5\,\mathrm{cells\,cm^{-3}}.
\end{equation}

\vspace{4pt}

\textbf{Predator--prey encounter radius.} We approximate the cells as spheres and define contact as their centers coming within a distance $r$, equal to the sum of their radii. Using a predator diameter of $d_a=0.3\,\mu\mathrm{m}$ from Wan \textit{et al.} (2026) \citep{Wan2026} and an assumed prey diameter of $d_p=0.5\,\mu\mathrm{m}$, we get:

\vspace{4pt}

\begin{equation}
r=\frac{d_a+d_p}{2}
=0.4\,\mu\mathrm{m}
=4.0\times10^{-5}\,\mathrm{cm}.
\end{equation}

\vspace{4pt}

\textbf{Encounter probability.} We assume suitable prey are independently and randomly located at a constant average density in three-dimensional space, corresponding to a homogeneous spatial Poisson model. For a straight path of length $L$ meters, we approximate the region within contact distance $r$ centimeters as a cylinder. Converting $L$ to centimeters, its volume is:

\vspace{4pt}

\begin{equation}
V(L)=\pi r^2(100L)\,\mathrm{cm^3}.
\end{equation}

\vspace{4pt}

The expected number of prey contacts is the suitable-prey density, $N_s$, multiplied by the cylinder volume. Since the volume increases in proportion to path length, we can write $\lambda(L)=\alpha L$, where $\alpha$ is the expected number of contacts per meter:

\vspace{4pt}

\begin{equation}
\lambda(L)=N_sV(L)=N_s\pi r^2(100L)=\alpha L.
\end{equation}

\vspace{4pt}

\begin{equation}
\alpha=N_s\pi r^2(100)
=0.377\,\mathrm{contacts\,m^{-1}}.
\end{equation}

\vspace{4pt}

Under the Poisson model, the probability of at least one contact along a path of length $L$ is:

\vspace{4pt}

\begin{equation}
P(\geq 1\mid L)
=1-e^{-\lambda(L)}
=1-e^{-0.377L}.
\end{equation}

\vspace{4pt}

For a one-meter path, the probability is:

\vspace{4pt}

\begin{equation}
P(\geq 1\mid L=1)
=1-e^{-0.377(1)}
\approx0.314\quad\text{(about 31\%).}
\end{equation}

\vspace{4pt}

Solving for the path length that gives a 95\% chance of at least one contact yields:

\vspace{4pt}

\begin{equation}
L_{95}
=\frac{-\ln(1-0.95)}{0.377}
=7.95\,\mathrm{m}
\approx8\,\mathrm{m}.
\end{equation}

\vspace{4pt}

\textbf{Travel time.} Wan \textit{et al.} (2026) infer that Aridivitia moves across surfaces using pili, but its whole-cell speed is unknown \citep{Wan2026}. To estimate a possible search time, we use reported surface-twitching speeds for other bacteria, including \textit{Pseudomonas} and \textit{Neisseria}, as referneces. These speeds range from $v=0.2$ to $1.6\,\mu\mathrm{m\,s^{-1}}$ \citep{Skerker2001,Eriksson2015}. Assuming continuous movement, the time required to travel $L_{95}=7.95\,\mathrm{m}$ at speed $v$ is:

\vspace{4pt}

\begin{equation}
T_{95}(v)=\frac{L_{95}}{0.0864v},
\end{equation}

\vspace{4pt}

where $v$ is in $\mu\mathrm{m\,s^{-1}}$ and the factor $0.0864$ converts that speed to $\mathrm{m\,day^{-1}}$.

\vspace{4pt}

\begin{align}
T_{95}(v)&=\frac{L_{95}}{v_d},\\
T_{95}(1.6)&=\frac{7.95}{0.0864(1.6)}
\approx58\,\mathrm{days},\\
T_{95}(0.2)&=\frac{7.95}{0.0864(0.2)}
\approx460\,\mathrm{days}.
\end{align}

\vspace{4pt}

Thus, the estimated travel time ranges from about 58 to 460 days. This calculation assumes uninterrupted movement and does not account for pauses, energetic costs, or the constraints of moving through soil.